\IfFileExists{aa.cls}{\documentclass{aa}}{\documentclass{aa_preview}}

\usepackage{graphicx}
\usepackage{booktabs}
\usepackage{amsmath}
\usepackage{txfonts}
\usepackage{placeins}
\usepackage{mathrsfs}
\usepackage{xcolor}

\usepackage{orcidlink}
\hypersetup{hidelinks}

\newcommand{\srcfullname}{SDSS~J160339.42+142047.7}
\newcommand{\src}{J1603}

\newcommand{\zsrc}{0.206}
\newcommand{\kms}{$\rm km\,s^{-1}$}

\newcommand{\sdssdate}{2008-04-12}

\newcommand{\desidate}{2022-06-08}

\newcommand{\hb}{\rm H$\beta$}
\newcommand{\ha}{\rm H$\alpha$}
\newcommand{\feii}{\rm Fe~{\sc ii}}

\newcommand{\oiii}{\rm [O~{\sc iii}]}
\newcommand{\nii}{\rm [N~{\sc ii}]}
\newcommand{\sii}{\rm [S~{\sc ii}]}
\newcommand{\oi}{\rm [O~{\sc i}]}

\def\ergscma{\rm erg~s$^{-1}$~cm$^{-2}$~{\AA}$^{-1}$}

\definecolor{RevisionBlue}{RGB}{0,0,190}
\DeclareRobustCommand{\rev}[1]{{\color{RevisionBlue}\bfseries\boldmath\let\sc\scshape #1}}

\makeatletter
\@ifclassloaded{aa}{}{\RequirePackage{natbib}}
\makeatother
\begin{document}

\title{
The exceptional properties of the changing-look AGN SDSS~J160339.42+142047.7: runaway supermassive black hole, binary, or warped-disk instability? }
\titlerunning{The CL AGN {\src}}

\author{
Zhu-Heng Yao\,\orcidlink{0009-0000-1228-2373}\inst{1}\corrauth{zhyao@bao.ac.cn}
\and Wei-Jian Guo\,\orcidlink{0000-0001-9457-0589}\inst{1,2}\email{guowj@bao.ac.cn}
\and Yuchang Li\,\orcidlink{0009-0003-1282-9131}\inst{3}\email{liysh96@mail2.sysu.edu.cn}
\and S. Komossa\inst{4}\corrauth{skomossa@mpifr.de}
\and Yue-Chang Peng\,\orcidlink{0009-0006-2592-7699}\inst{5,6}\email{pengyuechang@sjtu.edu.cn}
\and Shuo Zhai\,\orcidlink{0009-0005-4152-2088}\inst{1}\email{zhaishuo@bao.ac.cn}
\and Cheng Cheng\,\orcidlink{0000-0003-0202-0534}\inst{1}\email{chengcheng@bao.ac.cn}
\and Antonios Katsianis\inst{3}\email{katsianis@sysu.edu.cn}
\and Jing Wang\inst{1}\corrauth{wj@nao.cas.cn}
\and Da-Wei Xu\,\orcidlink{0000-0002-7475-7247}\inst{1}\corrauth{dwxu@nao.cas.cn}
\and Jian-Yan Wei\inst{1}\email{wjy@nao.cas.cn}
}

\authorrunning{Yao et al.}

\institute{
National Astronomical Observatories, Chinese Academy of Sciences, 20A Datun Road, Chaoyang District, Beijing 100101, China
\and
Centre for Extragalactic Astronomy, Department of Physics, Durham University, South Road, Durham, DH1 3LE, UK
\and
School of Physics and Astronomy, Sun Yat-sen University, Zhuhai Campus, 2 Daxue Road, Xiangzhou District, Zhuhai 519082, China
\and
Max-Planck-Institut f\"ur Radioastronomie, Auf dem H\"ugel 69, 53121 Bonn, Germany
\and
Department of Astronomy, School of Physics and Astronomy, Shanghai Jiao Tong University, 800 Dongchuan Road, Shanghai, 200240, China
\and
State Key Laboratory of Dark Matter Physics, School of Physics and Astronomy, Shanghai Jiao Tong University, Shanghai 200240, China\\
\date{Received \textbf{[date]}; accepted \textbf{[date]}}
}

\abstract
{
We investigate {\srcfullname} ({\src}) at $z={\zsrc}$, a newly identified changing-look AGN that transitioned from type~1 to type~1.9, accompanied by fading of the broad Balmer emission and the optical and mid-infrared continuum.
We decomposed the SDSS and DESI spectra and constructed high-minus-low difference spectra to isolate the variable broad-line emission.
In the SDSS high state, the blue components of broad {\hb} and {\ha} have velocity offsets of $-1739\pm84$ and $-1294\pm44$~{\kms}, respectively, whereas the {\oiii} wing shows a much smaller velocity offset of $\sim-250$~{\kms} despite a comparable line width to the blue component of broad {\hb}.
In the DESI low state, broad {\hb} is not significantly detected, while broad {\ha} remains blueshifted by $884\pm89$~{\kms};
the difference spectra further recover blueshifted variable {\hb} and {\ha} emission, confirming that the large velocity offset is associated with the variable BLR.
At the adopted black-hole mass and minimum kick speed, the estimated bound radius of 115 light-days exceeds the characteristic BLR radius of 21 light-days, so the blueshifted BLR could remain bound to an ejected SMBH.
An instability in a warped accretion disc offers the most natural explanation for both the double-peaked Balmer line profile and the changing-look event.
}

\maketitle
\nolinenumbers

\section{Introduction}
\label{sec:intro}

Supermassive black holes (SMBHs) are thought to coevolve with their host galaxies~\citep{FerrareseMerritt2000,KormendyHo2013}, and galaxy mergers provide a natural pathway for forming SMBH binaries that eventually coalesce~\citep{Begelman1980,Mayer2007}.
During a SMBH merger, anisotropic emission of gravitational waves can impart a recoil velocity to the merger remnant, displacing it from the host-galaxy centre~\citep{Merritt2004,Campanelli2007}.
If the recoiling SMBH (rSMBH) continues to accrete as an active galactic nucleus (AGN), it may retain its accretion disc and broad-line region (BLR) within its gravitationally bound radius~\citep{Loeb2007}, while the narrow-line region (NLR) remains associated with the host galaxy~\citep{BlechaLoeb2008}.
Such a scenario can produce velocity offsets between broad and narrow emission lines, providing an important spectroscopic signature of recoil~\citep{Bonning2007,Komossa2012}.

However, only a few rSMBH candidates with velocity-offset broad emission lines have been reported to date.
The first strong candidate is SDSS~J092712.65+294344.0 (J0927), whose broad emission lines are blueshifted by $\sim2650$~{\kms} relative to the narrow lines~\citep{Komossa2008b}.
Another notable case is the quasar 3C~186, which shows both a broad-line velocity offset and a kpc-scale projected displacement of the active nucleus \citep{Chiaberge2018,Chiaberge2025}.
In addition, Mrk~1018 provides a particularly relevant example, as its evolving broad-line velocity offsets motivated an oscillating rSMBH interpretation~\citep{Kim2018}, while the source also undergoes repeated changing-look (CL) transitions associated with accretion-state evolution~\citep{Lu2025}.

Therefore, CL AGNs, characterized by dramatic transitions between optical spectral types, provide a particularly useful time-domain view of velocity-offset BLRs.
As the broad-line emission weakens or disappears, multi-epoch spectroscopy and difference-spectrum analysis can make variability in the BLR more readily apparent~\citep{Kim2018,PottsVillforth2021,Guo2025b}.
Conversely, in a recoil scenario, displacement of the SMBH from the galactic nucleus can substantially change the gas supply~\citep{BlechaLoeb2008,Blecha2011}, potentially affecting its accretion state which is closely linked to CL behaviour~\citep{NodaDone2018,RicciTrakhtenbrot2023,Komossa2026}.

A velocity offset and especially a double-peaked line profile can also arise when one side of a rotating BLR emits more strongly than the other~\citep{Ward2024}. In a warped disc, a change in illumination or accretion rate could connect an evolving line profile to a change in optical type~\citep{Peng2025,Kaaz2023}.

In this work, we present {\srcfullname} (hereafter {\src}) at $z=\zsrc$, a newly identified CL AGN with a remarkable combination of spectroscopic properties including a velocity-offset BLR.
We combine multi-epoch spectroscopy and long-term optical and mid-infrared photometry to investigate the origin of its blueshifted broad-line emission.
We adopt a flat $\Lambda$CDM cosmology with $H_0=70\,{\rm km\,s^{-1}\,Mpc^{-1}}$, $\Omega_{\rm M}=0.3$, and $\Omega_{\Lambda}=0.7$.

\section{Data and analysis}
\label{sec:data}

\subsection{Spectroscopy}
\label{subsec:spec}

\begin{figure}
\centering
\includegraphics[width=\columnwidth]{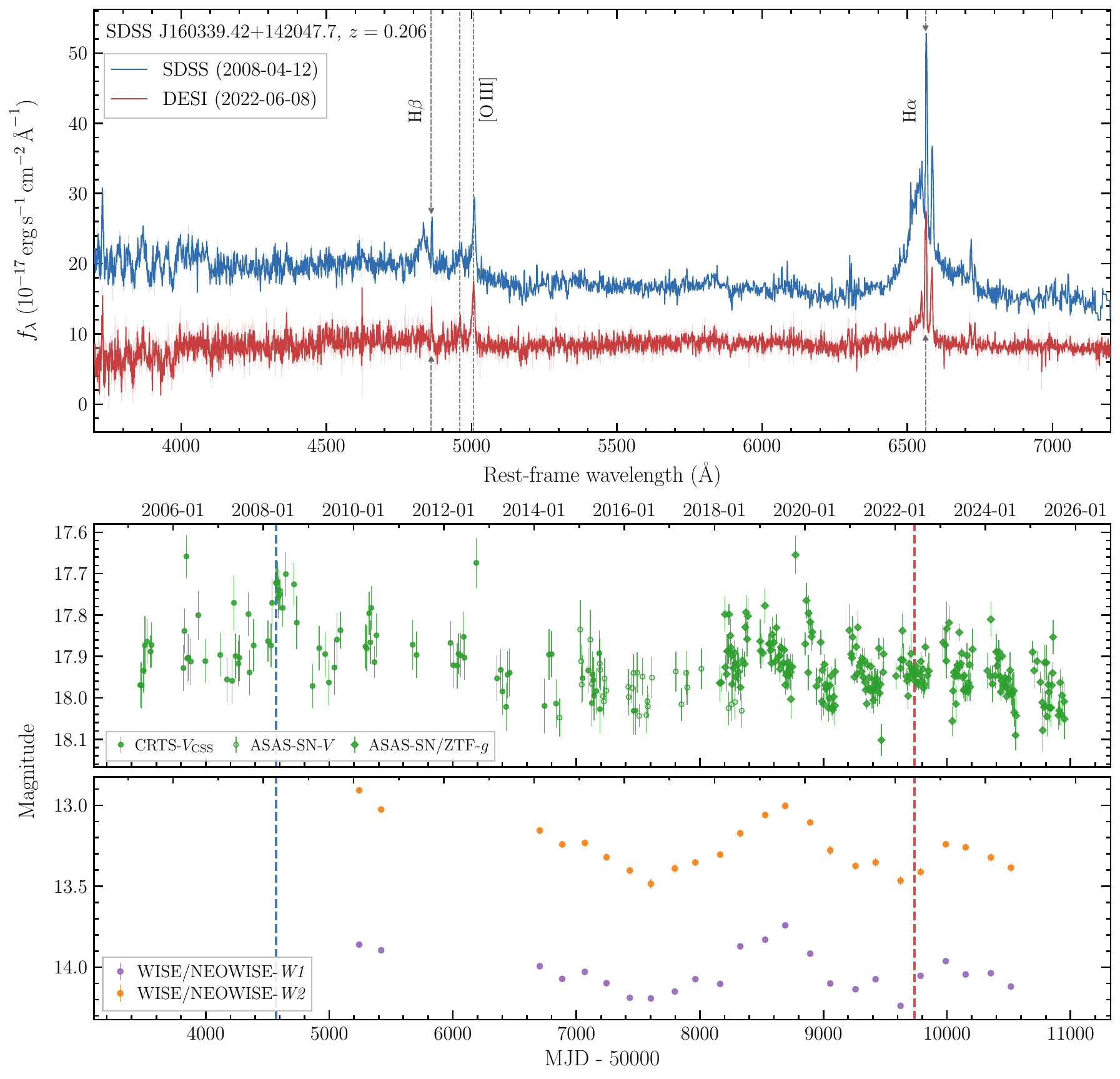}
\caption{
SDSS high-state spectrum (blue) and DESI low-state spectrum (red) of {\src}.
The lower panels show the long-term optical and mid-infrared light curves, with the dashed lines marking the SDSS and DESI spectroscopic epochs, respectively.
}
\label{fig:speclc}
\end{figure}

\begin{figure}[!t]
\centering
\includegraphics[width=\columnwidth]{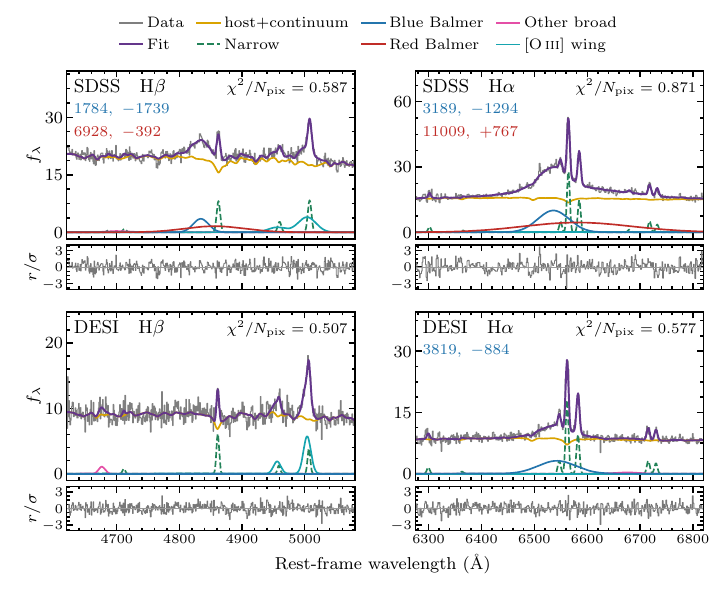}
\caption{
Spectral fits to the {\hb}+{\oiii} (left) and {\ha}+{\nii}+{\sii} (right) regions in the SDSS high state (top) and DESI low state (bottom).
The coloured annotations give the FWHM and centroid velocity offset from the local narrow-line core, both in {\kms}.
The lower panels show the residuals in units of the spectral uncertainty.
Flux densities are in units of $10^{-17}$~{\ergscma}.}
\label{fig:fitspec}
\end{figure}

We use optical spectra from the Sloan Digital Sky Survey (SDSS;~\citealt{York2000}) and the Dark Energy Spectroscopic Instrument (DESI;~\citealt{DESI2022,DESI2026}), obtained on {\sdssdate} and {\desidate}, respectively (Fig.~\ref{fig:speclc}).
The SDSS fiber-design position and the measured DESI fiber position lie $0.009''$ and $0.122''$, respectively, from the DESI target coordinates.
Both spectra were corrected for Galactic extinction using the dust map of~\citet{SchlaflyFinkbeiner2011} and the extinction law of~\citet{Cardelli1989} with $R_V=3.1$, and transformed to the rest frame at $z={\zsrc}$.
As shown in Figure~\ref{fig:fitspec}, we decomposed them with \texttt{pPXF}~\citep{Cappellari2017,Cappellari2023}, using stellar-population templates, a power-law continuum, narrow emission lines, and broad Balmer components.
In the SDSS spectrum, broad {\hb} and {\ha} were each modelled with two Gaussians (hereafter referred to as the blue and red components of each Balmer line), while the DESI spectrum required only a single broad {\ha} component, with no significant broad {\hb} detected.
The {\oiii} doublet was modelled with core and wing components, with each pair sharing the same velocity shift and width and a fixed $\lambda5007/\lambda4959$ flux ratio of 3;
narrow {\hb} was tied to the {\oiii} core.
Within the full-spectrum fit, narrow {\ha}, {\nii}, and {\sii} shared a velocity and width that were free to differ from those of the blue-region narrow lines.
The {\nii}$\lambda6548/\lambda6583$ ratio was fixed at 1:3, while {\sii}$\lambda6716/\lambda6731$ was free.
To isolate the variable spectral component, we constructed high-minus-low difference spectra from the SDSS and DESI observations using four alternative relative-flux scaling prescriptions and fitted the broad {\hb} and {\ha} profiles in each difference spectrum, as described in Appendix~\ref{app:diffspec}.

\subsection{Photometry}
\label{subsec:phot}

We compiled optical photometry from the Catalina Real-Time Transient Survey (CRTS;~\citealt{Drake2009}), the All-Sky Automated Survey for SuperNovae (ASAS-SN;~\citealt{Shappee2014,Kochanek2017}), and the Zwicky Transient Facility (ZTF;~\citealt{Bellm2019}), together with mid-infrared photometry from WISE/NEOWISE~\citep{Wright2010,Mainzer2014}.
The CRTS-$V_{\rm CSS}$, ASAS-SN-$V/g$, and ZTF-$g$ light curves were converted to relative fluxes and intercalibrated with \texttt{PyCALI}~\citep{Li2014,Li2024_pycali}, adopting ASAS-SN $V$ as the reference.
The optical data were then combined in 7-day bins, and the WISE/NEOWISE measurements were averaged by observing visit.
The resulting light curves are shown in Figure~\ref{fig:speclc}.

\section{Results}
\label{sec:res}

The SDSS epoch shows a type~1 state with prominent broad {\hb} and {\ha} emission.
In the DESI spectrum, broad {\ha} remains detectable but its flux decreases by a factor of $\sim7$, while broad {\hb} is no longer significantly detected, placing the source in a type~1.9 low state.
Around the DESI observation, the source is approximately 0.2~mag fainter in the optical than around the SDSS observation, while both $W1$ and $W2$ are fainter by approximately 0.4--0.5~mag relative to the earliest WISE observations.
The long-term optical and mid-infrared photometric behaviour is consistent with that commonly observed in CL AGNs~\citep{Sheng2017,Yang2018}.
The repeated optical variations further suggest that {\src} may undergo recurrent CL transitions~\citep{Guo2025a}, although additional spectroscopic epochs are required for confirmation.

In the SDSS spectrum, the narrow-line cores in the {\hb}+{\oiii} and {\ha}+{\nii}+{\sii} regions are centred at $+57\pm9$ and $+67\pm3$~{\kms}, respectively, in the adopted rest frame.
Relative to their neighbouring narrow-line cores, the blue {\hb} and {\ha} have velocity offsets of $-1739\pm84$ and $-1294\pm44$~{\kms}, respectively.

Furthermore, the SDSS {\oiii} wing, commonly associated with ionised-gas outflows in the NLR~\citep{Komossa2008a}, has a full width at half maximum (FWHM) of $2007\pm150$~{\kms}, comparable to the $1784\pm246$~{\kms} width of the blue {\hb}, but its velocity offset relative to the {\oiii} core is only $-250\pm70$~{\kms}.
Thus, the two components have similar widths, but the velocity offset of the
blue {\hb} is about 7 times that of the {\oiii} wing.
In the DESI low state, the {\oiii} wing remains only mildly blueshifted by $167\pm37$~{\kms}, although its FWHM decreases to $820\pm70$~{\kms};
meanwhile, the blue {\ha} remains detectable, with a velocity offset of $-884\pm89$~{\kms} relative to narrow {\ha}.

The CL transition makes the broad-line variability more apparent, while the difference spectra isolate the variable component.
Among the four relative-flux scaling prescriptions, the {\nii}+{\sii} scaling gives the lowest narrow-line residual and is adopted as the fiducial prescription;
the resulting broad {\hb} and {\ha} profiles peak at $-1115$ and $-1000$~{\kms}, respectively (Fig.~\ref{fig:fitspec-diff}).
Importantly, the strongly blueshifted broad {\ha} component persists into the CL low state, demonstrating that the velocity-offset BLR survives a substantial change in radiative state.
All main results are robust, independent on the presence or absence of faint {\feii} emission (See detail in Appendix \ref{app:fe2}).

\section{Discussion}

The spectrum of J1603 shows a remarkable combination of emission-line features.
First, in high-state, the broad Balmer lines appear double peaked, but with an extreme asymmetry between the blue and red components:
the blue {\hb} component is strong, relatively narrow, and highly blueshifted, while the red component has a lower peak and is much broader, with a centroid that is slightly blueshifted but consistent with the systemic velocity within the uncertainties.
The blue-to-red peak flux density ratios of the fitted components are 2.20 for {\hb} and 2.22 for {\ha}.
These properties allow for the possibility that we do not see a single double-peaked profile but rather two separate BLRs.
Second, the narrow {\oiii} component is either double peaked as well \citep[e.g., Fig. 1 of][]{Fu2012}, with a peak separation of 250~{\kms}, and/or more likely the second component represents an exceptional blue wing with a very large width of 2007~{\kms}.
Third, this broad {\oiii} component happens to have a similar width as the blue {\hb}, even though the kinematic shifts are very different.
Fourth, J1603 is a changing-look AGN that transitioned from type 1 to type 1.9 with a high-amplitude (factor 7) decrease in broad {\ha}.  
To explain these features, we discuss several scenarios in turn.

\subsection{Rejected scenarios: Chance projection, starburst wind, or TDE} 
A chance projection of two unrelated AGN can be excluded, since the blue BLR is not associated with a matching NLR from a foreground galaxy. 

Even though starburst-driven superwinds can produce broad Balmer lines up to FWHM $\sim$1000--2000~{\kms} \citep{Veilleux1995, Perrotta2021, Baggen2024}, these lines should not be highly blueshifted.
Involving selective extinction such that only the part directed towards the observer is visible, would require too much intrinsic line broadening, and there is no independent evidence for massive starburst activity, either.
The IR emission of J1603 is significantly variable requiring an AGN as its power source.

The tidal disruption and subsequent accretion of stars by SMBHs \citep{Rees1988} sometimes is accompanied by a strong emission-line response including highly asymmetric, shifted, and/or double-peaked Balmer lines \citep[e.g.,][]{Komossa2008c, Wang2011, Holoien2019} that then fade away as the stellar debris reservoir is exhausted, potentially matching the pattern observed in J1603.
However, the long-term continuum lightcurve of J1603 (Fig. \ref{fig:speclc}) is very different from TDEs that show a rapid decline on the timescale of months to years. 

\subsection{Extreme outflow}  

Next, we note that the FWHM of the blue {\hb} and the broad component of {\oiii} are nearly identical ($1784\pm246$ and $2007\pm150$~{\kms}, respectively).
This may represent a mere coincidence, given that blue {\hb} has a large negative velocity offset, while the {\oiii} wing is only mildly shifted.
Alternatively, it could indicate the presence of a massive outflow, launched with high velocity at BLR scales and progressing into the inner NLR where it has slowed down significantly.
The red {\hb} BLR at or near the systemic velocity would then represent the bulk of a disky BLR, and the blue component would represent a polar outflow.
Outflow components in the BLR and NLR, with significant gradients in velocity shifts, are not uncommon among AGN, however they are typically predominantly seen in the high-ionization emission lines \citep[e.g.,][]{Sulentic2007, CrenshawKraemer2000}. 
Further, our estimate (Appendix~\ref{app:mbh}) shows that the Eddington ratio, 0.04, is modest, implying that we do not expect a strong, radiation-pressure driven outflow from the accretion disk.

\subsection{GW-recoiling SMBH}

The large velocity offsets of the blue Balmer components relative to the narrow lines are consistent with a scenario in which a recoiling SMBH carries its BLR with it.
If the blue {\hb} offset of $1739$~{\kms} traces the line-of-sight recoil velocity, the bound radius at the minimum kick speed is about 115 light-days, roughly 5.6 times the estimated BLR radius of 21 light-days (Appendix~\ref{app:comp-rSMBHs}).
However, two features remain difficult to explain in a simple GW-recoil scenario.
First, the recoil velocity is not expected to change within decades.
Typical timescales are millions of years (e.g., Fig. 1 of \citealt{KomossaMerritt2008}), while there is an observed change of $\Delta v \sim$400~{\kms} of the blue {\ha} within 14 yrs.
It is still conceivable, that a restructuring of the BLR that comes with the physics that drive the changing look causes the BLR line profile to change such that it peaks at a velocity different from the recoil velocity. 
However, second, the presence of the red component of the BLR is inconsistent with the recoil scenario, since the whole BLR would remain bound to the recoiling SMBH. 

\subsection{Runaway SMBH following a three-body interaction}

Another mechanism that can lead to an SMBH ejection is a slingshot following a three-body encounter when a binary SMBH interacts with a third SMBH \citep{Saslaw1974} that entered the system, due to a merger with a third galaxy.
In our case, we require a minor merger, and these mergers are also the most common.
In this scenario, the observed blue component of the BLR is bound to the third, less massive SMBH that is ejected from the core \citep[indeed, the small broad line width would correspond to a low-mass SMBH as we find, for instance, in narrow-line Seyfert 1 galaxies;][]{Xu2012}. 
Further, the red component of the BLR would represent the circumbinary disk of the -- much more massive -- binary SMBH that would remain almost at or near the restframe velocity (or receive a kick in the opposite direction, depending on the relative masses).
This scenario therefore explains the presence of the red component that was inconsistent with the GW recoil scenario.
It also explains the much larger FWHM of the red component that reflects the higher total mass of the binary.
The complexity in the {\oiii} emission could then represent the disturbance of the NLR(s) due to the ongoing merger. 
Even though this scenario is attractive overall, the changing-look event should then only affect the blue component of the BLR bound to the runaway SMBH (or, alternatively, only the red component of the central binary SMBH), given the large spatial separation of the two independent systems.
This is not observed.
The simultaneous fading of the red component would then have to represent independent variability of the more massive system.
Therefore, next we turn our attention to alternative scenarios that do not require SMBH ejection. 

\subsection{Binary SMBH}
A velocity-offset BLR can also arise from orbital motion in a bound SMBH binary~\citep{Eracleous2012}.
In {\src}, the broad {\ha} profile changed substantially between the two epochs, making it difficult to determine whether the shift in the centroid of its blue component traces orbital motion.
If both SMBHs in a binary system retain (part of) their BLR, they will appear as BLR double-peakers where the red and blue components of the BLR reflect the Doppler shifts from the two SMBHs in orbital motion \citep[e.g.,][]{Begelman1980, Gaskell1983, Popovic2012, ShenLoeb2010}.
In another variant of this picture, for minor mergers (SMBH mass ratio $q<0.1$), the secondary BH will open a gap in the disk around the primary BH.
Its mini accretion disk would then illuminate the adjacent circumbinary and primary SMBH's disk and explain the blue component, while the broader red component peaked at or near restframe would represent the bulk of the primary's and circumbinary disk \citep{Tang2009, Marziani2026}.
The broader red component indeed has the larger integrated flux in both Balmer lines, despite its lower peak flux density.
If only one SMBH is active, a single BLR will undergo time-varying Doppler shifts that are consistent with orbital motion \citep[e.g.,][]{Mohammed2026}. 
The fact that the observed centroid of the blue {\ha} component does vary with time is therefore potentially consistent with a binary SMBH interpretation with an orbital timescale of decades. 
However, it has been well established that the majority of known kinematically variable BLR double-peakers that have been monitored for years or decades do not show the expected orbital motion and are rather interpreted as warped or distorted disks around single SMBHs \citep{Halpern1988, Runnoe2025}; see \citet{Mohammed2026} for one of the exceptions.
Dedicated multi-year follow-up spectroscopic monitoring is necessary to test binary SMBH scenarios further. 

\subsection{Instability in a warped disk around a single SMBH}

Warped or otherwise distorted disks or disk winds will produce asymmetric and/or double-peaked broad emission lines.
These double-peakers should vary on typical BLR orbital timescales, and are observed in a small fraction of all quasars, and especially in radio-loud systems \citep{Strateva2003, Ward2024}{\footnote{We searched for radio emission of J1603 in the FIRST data base. It is undetected with an upper limit on the 1.4 GHz flux density of $\sim$1 mJy.}}. 
Compared to the majority of double-peakers, J1603 stands out due to its extreme difference in FWHMs and peak fluxes of the blue and red components (see, e.g., the sample of \citealt{Shen2011} and \citealt{Fang2025} for comparison).
J1603 also underwent a significant changing-look event that requires explanation.
We speculate that an instability in a warped outer accretion disk \citep{Raj2021,RajNixon2021,Kaaz2023} does not only explain the double-peaked Balmer profile of J1603 but also the changing-look event.
In this model, warped disk tearing -- driven by Lense–Thirring precession around a spinning SMBH -- can destabilize accretion disks at large (outer) radii, producing high-amplitude accretion variability on timescales of years.

\section{Conclusions}

We report a newly identified CL AGN at $z={\zsrc}$.
Between the SDSS and DESI observations, {\src} changed from a type~1 to a type~1.9 state, accompanied by fading in the optical and mid-infrared bands.
The SDSS high-state broad blue {\hb} and {\ha} components and the DESI low-state broad {\ha} component are blueshifted by $1739\pm84$, $1294\pm44$, and $884\pm89$~{\kms}, respectively.
The difference spectra further isolate blueshifted variable Balmer emission, confirming that the large velocity offset is associated with the variable BLR.
While several possibilities can be rejected (chance projection, starburst wind, TDE), we identify three scenarios that represent potential explanations for the remarkable spectroscopic properties of J1603:
(1) A runaway SMBH or (2) a binary SMBH constitute very rare events and these scenarios have to be tested further by imaging observations (runaway SMBH) or multi-year spectroscopic monitoring (binary SMBH).
Scenario (3), an instability in a warped disk, has the advantage of explaining simultaneously the overall BLR profile as well as the changing-look event. 
This latter scenario is the more likely, given that an increasing number of BLR double-peakers with blue-red asymmetries have been identified in recent years \citep{Ward2024, Saha2025}. 
A return to the type 1 state would allow this interpretation to be tested with high-cadence reverberation mapping.

\begin{acknowledgements}
We thank the referee for constructive suggestions that helped us broaden the discussion of the physical interpretation of J1603.
We acknowledge the financial support from the National Natural Science Foundation of China under grants No. 12273054 and 12503019.
This study is supported by the National Key R\&D Program of China (grant Nos. 2024YFA1611702, 2024YFA1611700, 2024YFA1611604).

DESI construction and operations is managed by the Lawrence Berkeley National Laboratory.
This research is supported by the U.S. Department of Energy, Office of Science, Office of High-Energy Physics, under Contract No. DE–AC02–05CH11231, and by the National Energy Research Scientific Computing Center, a DOE Office of Science User Facility under the same contract.
Additional support for DESI is provided by the U.S. National Science Foundation, Division of Astronomical Sciences under Contract No. AST-0950945 to the NSF’s National Optical-Infrared Astronomy Research Laboratory;
the Science and Technology Facilities Council of the United Kingdom;
the Gordon and Betty Moore Foundation; the Heising-Simons Foundation;
the French Alternative Energies and Atomic Energy Commission (CEA); 
the Secretariat of Science, Humanities, Technology and Innovation (SECIHTI) of Mexico;
the Ministry of Science and Innovation of Spain, and by the DESI Member Institutions.
The DESI collaboration is honored to be permitted to conduct astronomical research on Iolkam Du’ag (Kitt Peak), a mountain with particular significance to the Tohono O’odham Nation.
\end{acknowledgements}

\IfFileExists{aa.bst}{\bibliographystyle{aa}}{\bibliographystyle{plainnat}}
\bibliography{ref}

\begin{appendix}
\nolinenumbers

\section{Difference spectra}
\label{app:diffspec}

Around the observed {\hb} and {\ha} wavelengths, the instrumental velocity resolutions are approximately 150 and 110~{\kms} for SDSS, and 71 and 61~{\kms} for DESI, respectively.
We degraded the DESI spectrum to the SDSS resolution, resampled both spectra onto a common 1~{\AA} rest-frame grid over 3800--7000~\AA, and constructed $f_{\lambda,{\rm diff}}=f_{\lambda,{\rm SDSS}}-a f_{\lambda,{\rm DESI}}$, where $a$ is the relative flux-scaling factor.
The spectral and scaling-factor uncertainties were propagated into the difference-spectrum errors.
Because of the different fibre apertures and observing conditions, we repeated the subtraction using four alternative relative-flux scaling prescriptions.
These were based on the combined {\nii}$\lambda\lambda6548,6583$ and {\sii}$\lambda\lambda6716,6731$ fluxes, the continuum-subtracted integrated {\oiii}$\lambda\lambda4959,5007$ flux including both the core and wing, the {\oiii} core flux, and emission-line-free host-dominated continuum windows.
The corresponding multiplicative factors are $1.31\pm0.07$, $1.76\pm0.11$, $1.20\pm0.11$, and $1.98\pm0.01$, respectively.
Their differences likely reflect aperture-dependent host contamination and residual spectrophotometric uncertainties; we therefore regard only features recovered under all four scalings as robust.

To quantify narrow-line residuals, we calculate the reduced chi-square over all masked narrow-line windows~\citep{vanGroningenWanders1992},
\begin{equation}
    \chi^2_{\nu,{\rm NL}}=\frac{1}{\nu_{\rm NL}}\sum_{i\in\mathcal{M}_{\rm NL}}\left[\frac{f_{{\rm diff},i}-f_{{\rm model},i}}{\sigma_{{\rm diff},i}}\right]^2,
\end{equation}
where $\mathcal{M}_{\rm NL}$ is the union of the masked windows and $f_{\rm model}$ includes the continuum and broad Balmer emission.
A value of $\chi^2_{\nu,\rm NL}\simeq1$ indicates that the residual is consistent with the spectral uncertainties.

The four scaling prescriptions yield $\chi^2_{\nu,\mathrm{NL}}=1.47$, $1.58$, $3.06$, and $4.56$ for the {\nii}+{\sii}, integrated-{\oiii}, {\oiii}-core, and host-continuum scalings, respectively.
The {\nii}+{\sii} scaling gives the lowest overall narrow-line residual and is therefore adopted as the fiducial prescription, while the other three are used as robustness checks.

\begin{figure*}
\centering
\includegraphics[width=0.92\textwidth]{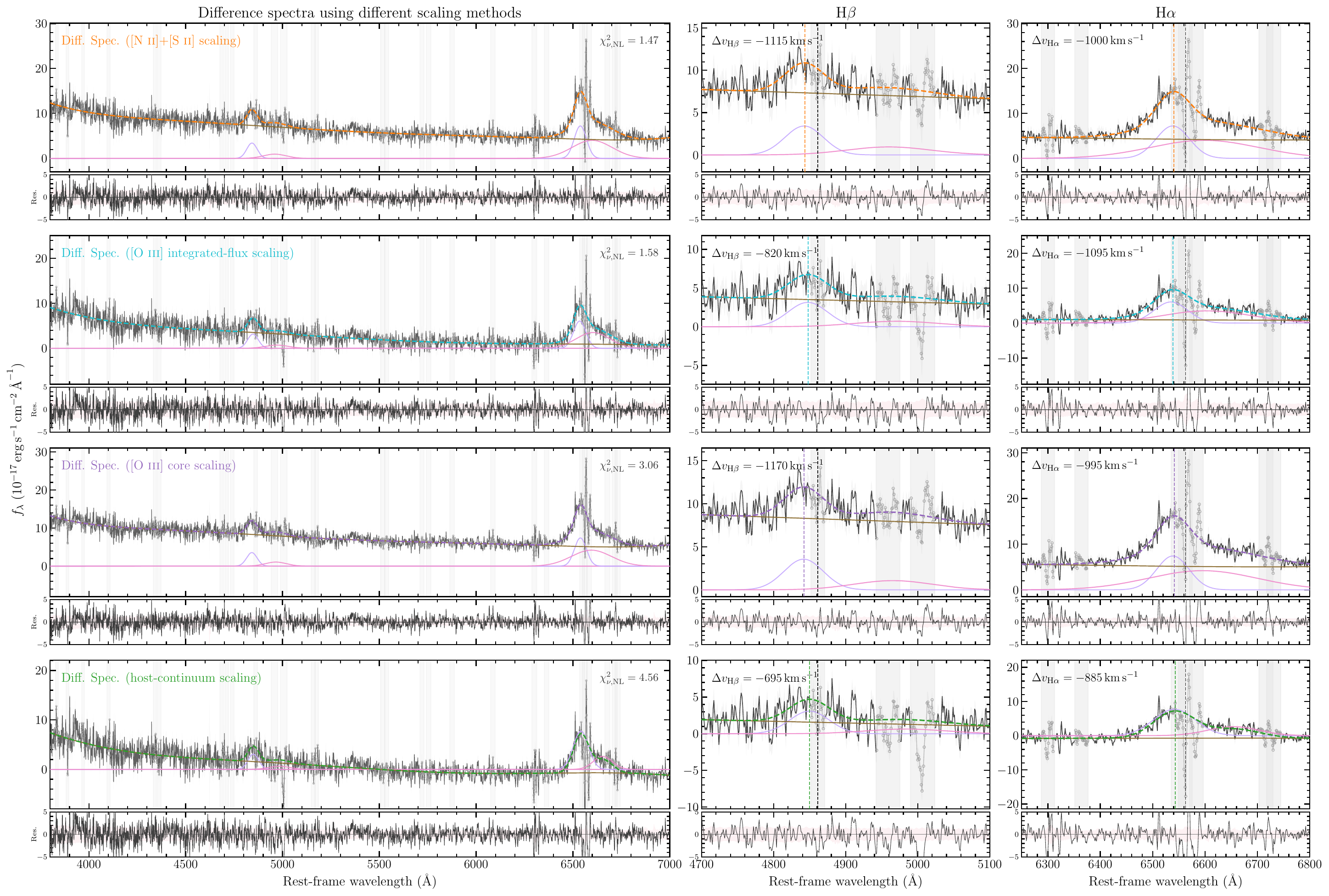}
\caption{
Difference spectra obtained using the {\nii}+{\sii}, integrated-{\oiii}, {\oiii}-core, and host-continuum scaling prescriptions, from top to bottom.
The columns show the full spectrum, {\hb}, and {\ha};
the coloured dashed vertical lines mark the peak velocities of the broad-line components.
}
\label{fig:fitspec-diff}
\end{figure*}

For each difference spectrum, the {\hb} and {\ha} profiles were fitted independently after masking the narrow lines to minimize contamination from narrow-line residuals.
A low-order function was used to describe the continuum, while each variable broad Balmer profile was represented by two Gaussian components.
The peak velocity and FWHM were measured from the complete summed broad-line model.
The high-minus-low subtraction largely removes the host-galaxy continuum and narrow-line emission, leaving residual spectra dominated by broad {\hb} and {\ha} emission (Fig.~\ref{fig:fitspec-diff}).
For the {\nii}+{\sii}, integrated {\oiii}, {\oiii}-core, and host-continuum scalings, the broad {\hb} peaks are $-1115$, $-820$, $-1170$, and $-695$~{\kms}, while the corresponding {\ha} peaks are $-1000$, $-1095$, $-995$, and $-885$~{\kms}, respectively (Table~\ref{tab:high-low-line-summary}).
Although less blueshifted than the offsets of the blue components in the SDSS spectrum of $-1739$ and $-1294$~{\kms} for {\hb} and {\ha}, respectively, all four scalings recover a blueshifted variable Balmer component, demonstrating that the feature cannot be attributed to the host spectrum, narrow-line residuals, or a particular flux normalization.

\begin{table*}[t]
\centering
\caption{Emission-line and stellar kinematics of {\src} and broad Balmer-line measurements from the difference spectra.}
\label{tab:high-low-line-summary}
\small
\setlength{\tabcolsep}{3pt}
\newcommand{\JkinCell}[2]{%
  \hphantom{$-0000$}\llap{$#1$}%
  \rlap{#2}\hphantom{${}\pm00000$}}
\newcommand{\JkinPM}[2]{\JkinCell{#1}{${}\pm#2$}}
\begin{tabular*}{\textwidth}{@{\extracolsep{\fill}}llcccc@{}}
\toprule
& & \multicolumn{2}{c}{Without {\feii}} & \multicolumn{2}{c}{With {\feii}} \\
\cmidrule(lr){3-4}\cmidrule(lr){5-6}
Spectrum & Component & $\Delta v$ (\kms) & FWHM (\kms) & $\Delta v$ (\kms) & FWHM (\kms) \\
\midrule
SDSS high state & {\hb}, blue       & \JkinPM{-1739}{84} & \JkinPM{1784}{246} & \JkinPM{-1711}{82} & \JkinPM{1850}{237} \\
(free centroids) & {\hb}, red   & \JkinPM{-392}{429} & \JkinPM{6928}{1046} & \JkinPM{-994}{432} & \JkinPM{10448}{1896} \\
                & {\ha}, blue       & \JkinPM{-1294}{44} & \JkinPM{3189}{109} & \JkinPM{-1297}{45} & \JkinPM{3187}{111} \\
                & {\ha}, red    & \JkinPM{+767}{178} & \JkinPM{11009}{411} & \JkinPM{+782}{192} & \JkinPM{10729}{431} \\
                & {\oiii} wing      & \JkinPM{-250}{70} & \JkinPM{2007}{150} & \JkinPM{-219}{68} & \JkinPM{2015}{162} \\
                & {\oiii} core      & \JkinCell{0}{} & \JkinPM{376}{25} & \JkinCell{0}{} & \JkinPM{369}{25} \\
                & Stellar absorption & \JkinPM{+18}{14} & \JkinPM{376}{35} & \JkinPM{+15}{14} & \JkinPM{357}{35} \\
\addlinespace
DESI low state  & Broad {\ha}       & \JkinPM{-884}{89} & \JkinPM{3819}{184} &                                       \JkinPM{-823}{96} & \JkinPM{3476}{201} \\
                & {\oiii} wing      & \JkinPM{-167}{37} & \JkinPM{820}{70} & \JkinPM{-164}{37} & \JkinPM{810}{71} \\
                & {\oiii} core      & \JkinCell{0}{} & \JkinPM{264}{32} & \JkinCell{0}{} & \JkinPM{265}{32} \\
                & Stellar absorption & \JkinPM{-19}{20} & \JkinPM{410}{54} & \JkinPM{-21}{19} & \JkinPM{397}{54} \\
\addlinespace
$F_{\rm high}/F_{\rm low}$ & Total broad {\ha} & \multicolumn{2}{c}{\JkinPM{6.80}{0.27}} & \multicolumn{2}{c}{\JkinPM{7.48}{0.45}} \\
                & {\oiii} wing & \multicolumn{2}{c}{\JkinPM{1.67}{0.16}} & \multicolumn{2}{c}{\JkinPM{1.76}{0.20}} \\
                & {\oiii} core & \multicolumn{2}{c}{\JkinPM{2.84}{0.55}} & \multicolumn{2}{c}{\JkinPM{2.79}{0.55}} \\
\midrule
\multicolumn{6}{@{}l}{Test} \\
\addlinespace[2pt]
SDSS high state & {\hb}, blue       & \JkinPM{-1743}{84} & \JkinPM{1893}{209} & \JkinPM{-1708}{88} & \JkinPM{2193}{235} \\
(tied centroids) & {\hb}, red    & \JkinCell{0}{\,(tied)} & \JkinPM{7337}{1182} & \JkinCell{0}{\,(tied)} & \JkinPM{17767}{6844} \\
                & {\ha}, blue       & \JkinPM{-1307}{46} & \JkinPM{2904}{108} & \JkinPM{-1310}{47} & \JkinPM{2901}{108} \\
                & {\ha}, red    & \JkinCell{0}{\,(tied)} & \JkinPM{10249}{354} & \JkinCell{0}{\,(tied)} & \JkinPM{9969}{423} \\
                & {\oiii} wing      & \JkinPM{-231}{67} & \JkinPM{1948}{146} & \JkinPM{-172}{57} & \JkinPM{1625}{159} \\
                & {\oiii} core      & \JkinCell{0}{} & \JkinPM{372}{25} & \JkinCell{0}{} & \JkinPM{349}{26} \\
                & Stellar absorption & \JkinPM{+18}{14} & \JkinPM{374}{34} & \JkinPM{+12}{14} & \JkinPM{347}{36} \\
\addlinespace
\midrule
\midrule
\multicolumn{2}{@{}l}{Difference spectra} & \multicolumn{2}{c}{Broad {\hb}} & \multicolumn{2}{c}{Broad {\ha}} \\
\cmidrule(lr){3-4}\cmidrule(lr){5-6}
Scaling reference & $a$ & $v_{\rm peak}$ (\kms) & FWHM (\kms) & $v_{\rm peak}$ (\kms) & FWHM (\kms) \\
\cmidrule{1-6}
{\nii}+{\sii}     & $1.31\pm0.07$ & \JkinPM{-1115}{520} & \JkinPM{4109}{1530} & \JkinPM{-1000}{258} & \JkinPM{4638}{354} \\
Integrated {\oiii} & $1.76\pm0.11$ & \JkinPM{-820}{641} & \JkinPM{4144}{919} & \JkinPM{-1095}{405} & \JkinPM{4770}{419} \\
{\oiii} core (joint fit) & $1.20\pm0.11$ & \JkinPM{-1170}{466} & \JkinPM{4133}{1556} & \JkinPM{-995}{285} & \JkinPM{4571}{350} \\
Host continuum    & $1.98\pm0.01$ & \JkinPM{-695}{582} & \JkinPM{4094}{720} & \JkinPM{-885}{632} & \JkinPM{4813}{352} \\
\bottomrule
\end{tabular*}
\par\smallskip
\begin{minipage}{\textwidth}
\footnotesize
\textit{Notes.}
Negative velocities denote blueshifts.
For each of the SDSS and DESI spectra, $\Delta v$ is measured relative to the narrow lines in the same epoch:
the {\oiii} core serves as the reference for broad {\hb} and the {\oiii} wing, and narrow {\ha} serves as the reference for broad {\ha}.
\end{minipage}
\end{table*}

\section{{\feii} emission and peak shift of the red component of the Balmer lines}
\label{app:fe2}

\begin{figure*}
\centering
\includegraphics[width=\textwidth]{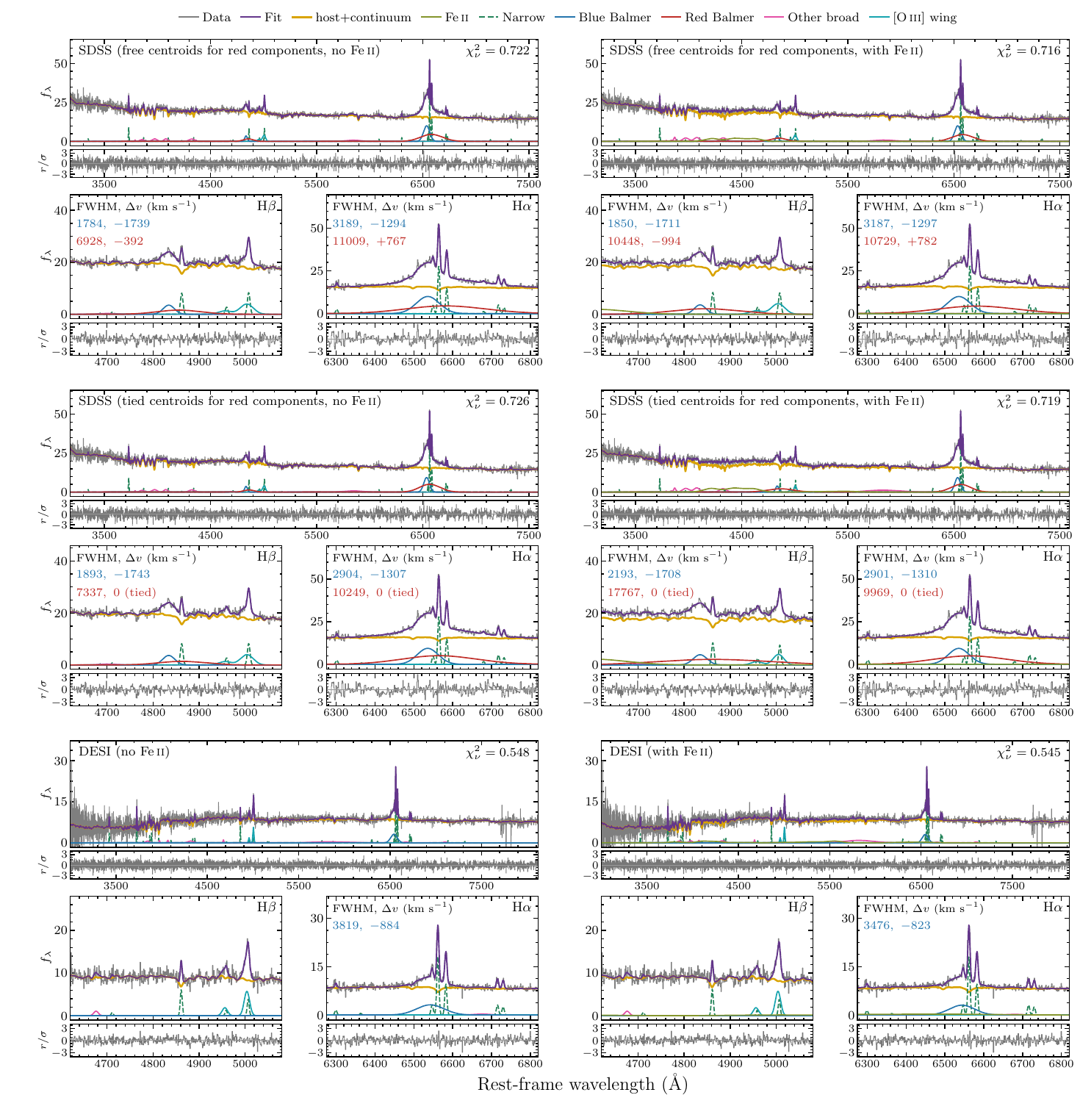}
\caption{
Spectral fits without (left) and with (right) {\feii} emission.
In the SDSS high state, the centroids of the red Balmer components are free (top) or tied to the corresponding narrow lines (middle).
The bottom row shows the DESI low-state fits.
Flux densities are in units of $10^{-17}$~{\ergscma}.}
\label{fig:fitspec-test}
\end{figure*}

The optical spectra do not show any obvious {\feii} emission complexes, and given the low accretion rate we typically do not expect any, either \citep{Boroson1992, Xu2012}.
To test for the presence of faint {\feii} emission that could potentially contribute to the broad components of the Balmer lines and especially the red wings, we have re-fit both spectra using the {\feii} template of \citet{Ilic2023} (Fig.~\ref{fig:fitspec-test} and Table~\ref{tab:high-low-line-summary}).
We find that the presence of weak {\feii} emission is possible but not required.
If included, none of the main results is affected.
Changes in the fit results for {\ha} are negligible.
The width of the red {\hb} increases from $6928\pm1046$ to $10448\pm1896$~{\kms}.

Next, we tested whether the faint red components of the Balmer lines require a redshift or can also be consistent with the systemic velocity.
In this approach, the centroid of the red {\ha} and {\hb} was tied to that of the narrow component, while leaving its width and flux free. 
We then obtain a fit with a similar reduced $\chi^2$, a larger FWHM for the red {\hb}, and nearly the same FWHM for the red {\ha}.
Therefore, in the discussion we allow for either a redshift or the systemic velocity.

\section{Black-hole mass}
\label{app:mbh}

The stellar velocity dispersions were measured by full-spectrum fitting with \texttt{pPXF} using E-MILES stellar population templates~\citep{Vazdekis2016} over the rest-frame air-wavelength ranges of 3177--7587~{\AA} for SDSS and 2999--8122~{\AA} for DESI.
The stellar velocity dispersions measured from the SDSS and DESI spectra are $159\pm15$ and $174\pm23$~{\kms}, respectively.
As these measurements are mutually consistent, we adopt their inverse-variance weighted mean, $\sigma_\star=164\pm12$~{\kms}.
Using the $M_{\rm BH}$--$\sigma_\star$ relation of~\citet{McConnellMa2013}
\begin{equation}
    \log\left(\frac{M_{\rm BH}}{M_\odot}\right)=(8.32\pm0.05)+(5.64\pm0.31)\log\left(\frac{\sigma_\star}{200~\rm km\,s^{-1}}\right), 
\end{equation}
and accounting for the propagated uncertainties in $\sigma_\star$ and the fitted coefficients, as well as the intrinsic scatter of 0.38~dex, we obtain $\log(M_{\rm BH}/M_\odot)=7.83\pm0.43$.

We additionally calculated the virial product (VP), defined as~\citep{Peterson2004}
\begin{equation}
    {\rm VP}=\frac{R_{\rm BLR}\,{\rm FWHM}_{\rm broad\,H\beta}^2}{G}.
\end{equation}
The host-subtracted AGN continuum derived from the SDSS high-state spectral decomposition gives $L_{5100}\equiv\lambda L_\lambda(5100)=3.99\times10^{43}~{\rm erg\,s^{-1}}$.
Adopting the $R_{\rm BLR}$--$L_{5100}$ relation of~\citet{Bentz2013},
\begin{equation}
\label{eq:rl}
    \log\left(\frac{R_{\rm BLR}}{{\rm light\ day}}\right)=(1.527\pm0.031)+0.533^{+0.035}_{-0.033}\log\left[\frac{\lambda L_\lambda(5100)}{10^{44}\,{\rm erg\,s^{-1}}}\right],
\end{equation}
and accounting for its intrinsic scatter of 0.19~dex, we obtain $R_{\rm BLR}=20.63^{+11.55}_{-7.41}$ light-days.
For the complete broad {\hb} profile, with an FWHM of $2312\pm402$~{\kms}, this gives $\log({\rm VP}_{\rm full}/M_\odot)=7.33\pm0.25$.
For comparison, the dominant blue component has an FWHM of $1784\pm246$~{\kms} and yields $\log({\rm VP}_{\rm blue}/M_\odot)=7.11\pm0.23$.
The uncertainties combine the prediction uncertainty in $R_{\rm BLR}$ and the FWHM measurement errors in quadrature in logarithmic space.
These black-hole mass estimates are mutually consistent within their uncertainties, providing no evidence for strongly non-virial BLR dynamics.

Adopting a bolometric correction of $L_{\rm bol}=9L_{5100}$~\citep{Kaspi2000} and an Eddington luminosity of $L_{\rm Edd}=1.26\times10^{38}(M_{\rm BH}/M_\odot)~{\rm erg\,s^{-1}}$ ~\citep{Shankar2013}, we obtain an Eddington ratio $\lambda_{\rm Edd}=L_{\rm bol}/L_{\rm Edd}\simeq0.04$.
Thus, {\src} is not a high-Eddington-ratio AGN, consistent with the lack of prominent optical {\feii} emission in either epoch.

\section{Narrow-line excitation evolution}
\label{app:nlr}

\begin{figure*}
\centering
\includegraphics[width=\textwidth]{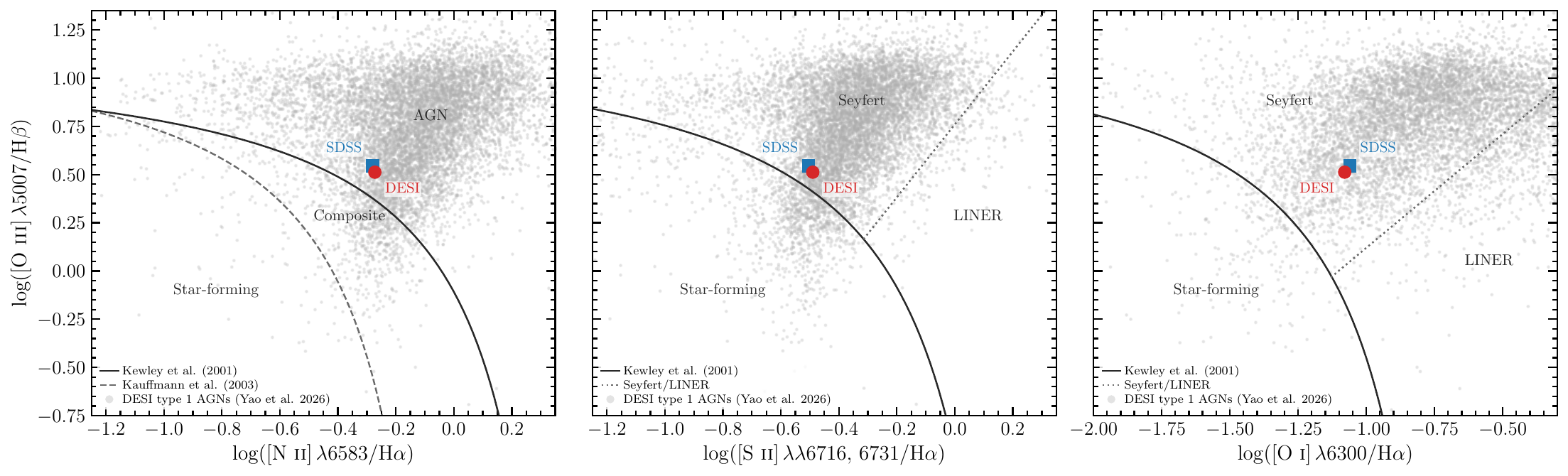}
\caption{
BPT diagnostic diagrams comparing the SDSS and DESI narrow-line excitation of {\src} using the {\nii}/{\ha}, {\sii}/{\ha}, and {\oi}/{\ha} diagnostics.
Blue squares and red circles mark the two epochs, grey points show the DESI type~1 AGN sample of~\citet{Yao2026}, and the diagnostic boundaries follow~\citet{Kewley2001,Kauffmann2003,Kewley2006}.
}
\label{fig:bpt}
\end{figure*}

As shown in Fig.~\ref{fig:bpt}, we compare the narrow-line excitation in the SDSS and DESI epochs using the standard BPT diagnostic diagrams~\citep{Baldwin1981}, adopting the star-forming/AGN demarcations of~\citet{Kewley2001,Kauffmann2003} and the Seyfert/LINER divisions of~\citet{Kewley2006}.
The low-ionisation ratios are consistent within their uncertainties: $\log$({\nii}/{\ha}) changes from $-0.281\pm0.019$ to $-0.272\pm0.020$, $\log$({\sii}/{\ha}) from $-0.505\pm0.081$ to $-0.490\pm0.086$, and $\log$({\oi}/{\ha}) from $-1.060\pm0.101$ to $-1.079\pm0.179$.
Using the total narrow {\oiii}$\lambda5007$ flux, including both the core and wing components, $\log$({\oiii}/{\hb}) changes from $0.545\pm0.037$ to $0.512\pm0.049$.
The corresponding DESI-minus-SDSS change is only $-0.033\pm0.061$~dex.
Thus, despite the pronounced evolution of the continuum and broad Balmer emission, none of the standard narrow-line diagnostic ratios shows significant evolution.

\section{Comparison with previously proposed recoil and runaway candidates}
\label{app:comp-rSMBHs}

Several previously proposed recoil candidates provide useful points of comparison with {\src}.
In J0927, the original recoil interpretation was based on two distinct emission-line systems, with broad {\hb} detected but {\ha} outside the spectral coverage~\citep{Komossa2008b}.
Subsequent observations placed the host molecular gas at the redshift of the broad lines, challenging the original recoil interpretation~\citep{Decarli2014}.
In {\src}, prominent blueshifted components are independently detected in both broad {\hb} and {\ha}, and the blue {\ha} emission remains visible in the low state.

The blue {\hb} component in {\src} has a velocity offset of $-1739\pm84$~{\kms} relative to the neighbouring narrow-line core, compared with a host-referenced blueshift of $1310\pm21$~{\kms} for the BLR in 3C~186~\citep{Chiaberge2025}.
In 3C~186 the quasar is also spatially offset from the host centre.
Spatial and spectroscopic offsets likewise motivated the early interpretation of CID-42 as a recoil candidate~\citep{Civano2010}.
Subsequent JWST imaging, however, revealed a stellar bulge around each nucleus, establishing CID-42 as a pre-coalescence galaxy merger and ruling out the proposed recoil interpretation~\citep{Li2024}.
For {\src}, high-angular-resolution imaging could test whether the active nucleus is displaced from the host centre~\citep{Blecha2016}.

Mrk~1018 provides a close CL analogue.
Its proposed recoil interpretation was based on the long-term velocity evolution of the blue and red broad {\ha} components~\citep{Kim2018}.
In {\src}, both broad Balmer profiles require a second, red component in the high state, while only the blue {\ha} component is securely detected in the low state.
The SDSS--DESI difference spectra isolate the blueshifted variable emission in both Balmer lines during the CL transition. Continued spectroscopic monitoring could test for secular evolution of the broad-line velocities, as investigated in Mrk~1018.

For {\src}, we can also test whether gas at the estimated BLR radius could remain bound to a recoiling SMBH.
The stellar velocity dispersion gives $\log(M_\bullet/M_\odot)=7.83\pm0.43$ (Appendix~\ref{app:mbh}).
If the velocity shift of the blue {\hb} component traces the line-of-sight recoil velocity, its measured value of $1739\pm84$~{\kms} gives the minimum kick speed.
The characteristic bound radius is~\citep{BlechaLoeb2008,Komossa2012}
\begin{equation*}
  r_{\rm bound}=\frac{GM_\bullet}{v_{\rm kick}^2}
  \simeq 115\,\text{light-days}
  \left(\frac{M_\bullet}{10^{7.83}\,M_\odot}\right)
  \left(\frac{v_{\rm kick}}{1739\,\mathrm{km\,s^{-1}}}\right)^{-2}.
\end{equation*}
At the central mass estimate and the minimum kick speed, this radius is about 5.6 times the characteristic BLR radius of $\sim$21 light-days inferred from the $R_{\rm BLR}$--$L_{5100}$ relation (Eq.~\ref{eq:rl}).
For comparison, the {\hb} lag in PG~2130+099 varied by a factor of about two, possibly owing to geometric dilution~\citep{Yao2024}.
Even a BLR twice the estimated size in {\src} ($\sim$42 light-days) would lie within the bound radius at the minimum kick speed.
A larger three-dimensional kick would reduce the bound radius, so BLR retention is dynamically possible for a range of recoil geometries.

\end{appendix}

\end{document}